\documentclass[aip, jcp, amsmath,amssymb, reprint]{revtex4-2}
\usepackage{hyperref}
\usepackage{graphicx}
\graphicspath{{figures/}}
\usepackage{dcolumn}
\usepackage{bm}
\usepackage[utf8]{inputenc}
\usepackage[T1]{fontenc}
\usepackage{mathptmx}
\usepackage{etoolbox}
\usepackage[capitalize]{cleveref}
\usepackage{xcolor}

\makeatletter
\def\@email#1#2{
 \endgroup
 \patchcmd{\titleblock@produce}
  {\frontmatter@RRAPformat}
  {\frontmatter@RRAPformat{\produce@RRAP{*#1\href{mailto:#2}{#2}}}\frontmatter@RRAPformat}
  {}{}
}%
\makeatother
\begin{document}

\preprint{J. Chem. Phys. \textbf{163}, 154503 (2025)}

\title{Formation of hexagonal binary crystals in additive hard disk mixtures}

\author{Appala Naidu Rayavarapu}
\affiliation{Department of Chemical Engineering, National Institute of Technology Warangal, Telangana 506004, India}
\author{Navid Panchi}
\affiliation{Institute for Multiscale Simulation, Friedrich-Alexander-Universit\"at Erlangen-N\"urnberg,  91058 Erlangen, Germany}
\author{Michael Engel}
\email{michael.engel@fau.de}
\affiliation{Institute for Multiscale Simulation, Friedrich-Alexander-Universit\"at Erlangen-N\"urnberg,  91058 Erlangen, Germany}
\author{Praveen K. Bommineni}
\email{praveen@nitw.ac.in}
\affiliation{Department of Chemical Engineering, National Institute of Technology Warangal, Telangana 506004, India}

\begin{abstract}
The hard disk model is a foundational system for understanding two-dimensional phase behavior.  
Its extension to binary mixtures introduces additional structural complexity and kinetic constraints that hinder the formation of ordered phases.  
Although geometric constructions predict a variety of binary crystals at high densities, these phases often fail to self-assemble in simulations due to slow dynamics and competing phase separation.  
Here, we investigate the spontaneous formation of the $\text{H}_2$ hexagonal binary hard disk crystal in additive mixtures using event-driven molecular dynamics.  
We show that crystallization is highly sensitive to thermodynamic conditions, requires long equilibration, and is facilitated by particle swap moves.  
Despite its high packing fraction, the $\text{H}_2$ crystal forms spontaneously at equimolar composition and near-ideal size ratio but is kinetically hindered at intermediate densities by the formation of competing one-component hexagonal phases.  
Our results identify the conditions under which $\text{H}_2$ binary crystals spontaneously form and show that their emergence can proceed through non-classical nucleation pathways involving metastable intermediates.  
These findings offer new insights into entropy-driven self-assembly in two-dimensional mixtures and inform strategies for realizing complex order in colloidal and granular materials.
\end{abstract}

\maketitle

\noindent\textit{This article may be downloaded for personal use only. Any other use requires prior permission of the author and AIP Publishing. This article appeared in J. Chem. Phys. \textbf{163}, 154503 (2025) and may be found at \url{https://doi.org/10.1063/5.0293041}.}

\section{Introduction}

The self-assembly of colloidal particles is a versatile route to mesoscale materials with complex order~\cite{Boles2016,Bassani2024,Royall2024}.  
Hard particle models provide fundamental insight into entropy-driven ordering in such systems.  
In two and three dimensions, the simplest of these models are hard disks and hard spheres, respectively.  
Over sixty years ago, early simulations of monodisperse hard particles revealed first-order phase transitions~\cite{Alder1957,Wood1957,Alder1962}.  
Since then, the crystallization of hard spheres, both in pure form and in mixtures, has been extensively explored through simulations and experiments~\cite{Auer2001,Pusey1986,Bartlett1992,Eldridge1993,Bommineni2020,Bommineni2019,Cabane2016,Lindquist2018}.  
These studies have produced a comprehensive understanding of three-dimensional phase behavior.  
While monodisperse hard spheres form simple close-packed structures, binary mixtures can assemble into a wide variety of complex phases~\cite{Bartlett1992,Tkachenko2016}, including NaCl, CsCl, Laves, AlB$_{2}$, and NaZn$_{13}$.

In two dimensions, monodisperse hard disks exhibit a two-step melting transition: first-order fluid-to-hexatic followed by continuous hexatic-to-solid~\cite{Bernard2011,Engel2013,Thorneywork2017}.  
Even slight size disparity suppresses the hexatic phase~\cite{Russo2017}, and at larger disparities, geometric constructions predict a variety of binary crystals~\cite{Likos1993,Kennedy2006,Fernique2021,Bedaride2022,Fernique2023,Fernique2024}.  
Although such phases are expected to appear in the infinite-pressure limit, their spontaneous emergence at moderate packing fractions remains largely unexplored.  
Simulations of additive binary hard disks often report disordered or phase-separated states, with only small crystalline grains and no long-range binary order~\cite{Doty2002,Huerta2012,Isobe2016,Isobe2016a}.  
As a result, binary hard disk mixtures have been widely regarded as good glass formers, particularly at carefully tuned size ratios that inhibit crystallization~\cite{Speedy1999,Perera1999,Donev2006,Yunker2010,H2020,Huerta2012,Ghimenti2024,Bolton-Lum2024}.

Recent advances have aimed to overcome these limitations.  
Non-additive interactions, floppy-box Monte Carlo, quasi-two-dimensional confinement, and soft-particle models have enabled the discovery of new binary crystals and quasicrystals~\cite{Fayen2020,Downs2021,Fayen2023,Raybin2023,Shahriar2025,Bedolla2024,Plati2024a,Plati2024,Li2020}.  
However, these approaches either introduce modified interactions or impose external constraints that obscure the intrinsic self-assembly pathways of the original system.  
To date, no systematic study has demonstrated the formation of complex binary crystals in additive hard disk mixtures under unbiased conditions.

Here, we investigate the spontaneous formation of the $\text{H}_2$ binary crystal~\cite{Kennedy2006,Bedaride2022,Fernique2024}, a hexagonal structure that achieves its densest packing at equimolar composition and a size ratio of $\alpha = 0.638$.  
The $\text{H}_2$ crystal belongs to a broader class of binary hard disk structures,  triangular (T), square (S), or hexagonal (H), each defined by a characteristic tiling, unit cell geometry, and an ideal combination of size ratio and composition~\cite{Likos1993,Fernique2023}.  
Using event-driven molecular dynamics simulations, we explore the crystallization behavior of additive mixtures and compute the packing fraction--pressure equation of state across a range of parameters.  
We find that spontaneous binary crystallization is suppressed by phase separation into single-species domains of hexagonal large disk crystals ($\text{HEX}_L$) and hexagonal small disk crystals ($\text{HEX}_S$), but this kinetic barrier can be overcome by incorporating particle swap moves.  
With this approach, we observe the self-assembly of nearly defect-free $\text{H}_2$ crystals under equilibrium conditions.  
Our simulations reveal non-classical nucleation pathways involving metastable intermediate states and show that entropy alone can stabilize complex binary structures in two dimensions.

\begin{figure}
\includegraphics[scale=0.4]{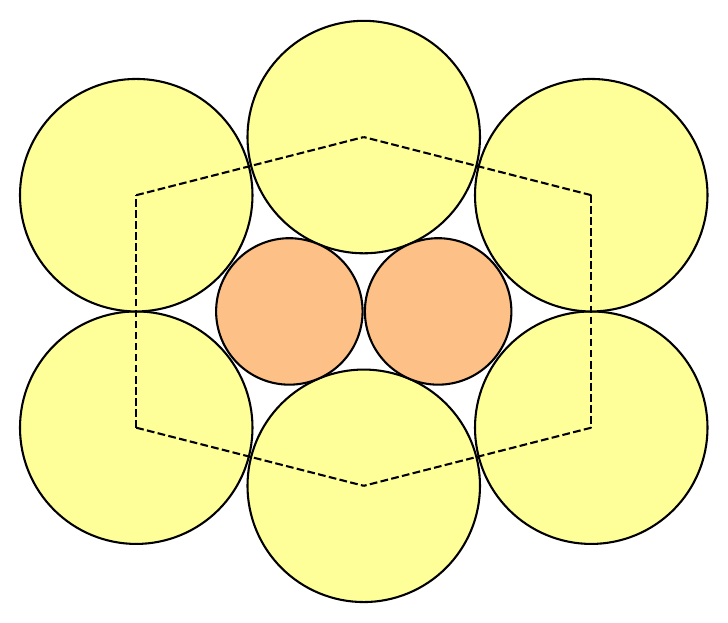}
\caption{
The $\text{H}_2$ crystal consists of a hexagonal arrangement of six large disks surrounding two small disks.
Each small disk is surrounded by one small disk and four large disks, while each large disk has four small disk neighbors and three large disk neighbors.
This densest packing of $\text{H}_2$ is found at a composition of $x = 0.5$ and a size ratio $\alpha = 0.638$.
Dashed lines indicate the fundamental hexagon tile that forms a unit cell.
}
\label{fig:lattice} 
\end{figure}

\section{Hard Disk Model and Structure Analysis}

In the binary hard disk system, interactions between small and large disks with diameters $\sigma_S$ and $\sigma_L$ are modeled as hard particle interactions.  
The interaction potential is defined as  
\begin{equation}  
V(r) =  
\begin{cases}  
\infty, & r < \sigma_{ij} \\  
0, & r \geq \sigma_{ij}  
\end{cases}  
\end{equation}  
where $r$ is the distance between the centers of two disks $i$ and $j$, and the contact distance is given by $\sigma_{ij} = (1 - \Delta)\frac{\sigma_i + \sigma_j}{2}$.  
Here, $\Delta$ is the non-additivity parameter.  
For $\Delta = 0$, the model is additive; for $\Delta \ne 0$, the model is non-additive.  
The phase behavior is governed by two parameters: the size ratio $\alpha = \sigma_S / \sigma_L$ and the composition $x = N_S / N$, where $N_S$ ($N_L$) is the number of small (large) disks and $N=N_S+N_L$ is the total number of disks.
The packing fraction of the binary mixture is defined as  
\begin{equation}  
\phi = \frac{\pi}{4A} \left( N_S \sigma_S^2 + N_L \sigma_L^2 \right),  
\end{equation}  
where $A$ is the area of the simulation box.  
Simulations are performed using event-driven molecular dynamics, as described in our previous work~\cite{Bommineni2019,Bommineni2020}.

Geometric construction has identified a number of densest packing structures in additive hard disk mixtures~\cite{Likos1993,Kennedy2006,Fernique2021,Fernique2023,Bedaride2022,Fernique2024}.  
Likewise, in non-additive hard disk mixtures, floppy-box Monte Carlo simulations at infinite pressure and experiments have revealed additional crystal and quasicrystal phases~\cite{Fayen2020,Raybin2023,Fayen2024,Plati2024,Bedolla2024}.  
A prominent structure, which occupies a large region of the $\alpha$--$\Delta$ infinite-pressure phase diagram~\cite{Fayen2020} at the equimolar composition $x = 0.5$, is the $\text{H}_2$ crystal.  
The $\text{H}_2$ crystal achieves its highest packing fraction of $\phi_\text{max} \approx 0.9106$ at the ideal size ratio $\alpha \approx 0.638$, which remains relatively close to one~\cite{Kennedy2006,Bedaride2022}.

We employed a two-step procedure using the software package \texttt{freud}~\cite{freud2020} to identify crystal grains.  
First, we identified crystalline particles by analyzing the geometry of their nearest-neighbor shell (obtained from a Voronoi construction) and applying a threshold to the $k$-atic order parameter.  
Particles in $\text{HEX}_S$ or $\text{HEX}_L$ crystals were defined as those having six nearest neighbors and a hexatic (6-atic) order parameter above 0.75.  
In the $\text{H}_2$ crystal (\cref{fig:lattice}), a small particle has five neighbors (four large and one small) with a 5-atic parameter above 0.75, while a large particle has seven neighbors (three large and four small) with a 7-atic parameter above 0.75.  
Second, we clustered crystalline particles into grains.  
We tested various threshold values for the $k$-atic parameters and found that cluster sizes were only weakly affected.

As a robustness check, we also applied the two-dimensional Solid-Angle Nearest-Neighbor extended (SANNex) algorithm~\cite{Daigo2024} for neighbor identification and subsequent cluster-size analysis.
Unlike the Voronoi construction, which defines neighbors based on tessellation, SANNex identifies the minimal set of particles whose angular coverage around a given particle exceeds $2\pi$.
This yields a purely geometric, parameter-free neighbor definition.
We used SANNex to verify that our cluster-size distributions and grain identification were not biased by the choice of neighbor definition.

\section{Simulation Results}

\subsection{Equation of State}

\begin{figure*}
\centering
\includegraphics[width=0.9\linewidth]{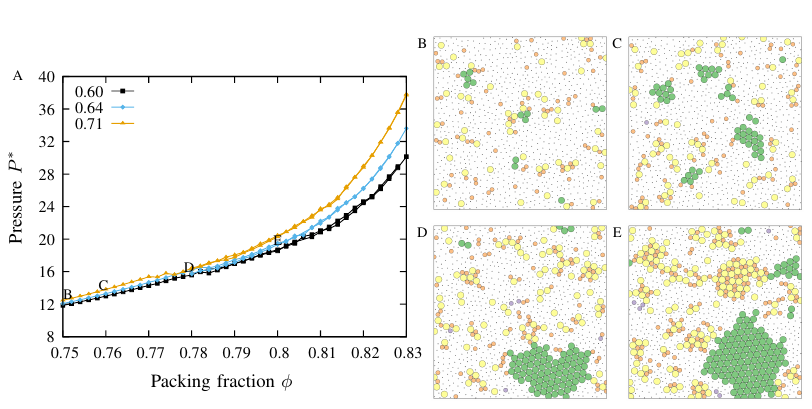}
\caption{
Crystallization of binary hard disk mixtures without swap moves.  
\textbf{A,} Packing fraction vs. pressure equation of state at size ratios $\alpha = 0.60$, $0.64$, and $0.71$.  
Snapshots show: 
\textbf{B,} Disordered fluid mixture at the beginning of the simulation;  
\textbf{C,} Emergence of precritical nuclei composed of large particles (shown in green);  
\textbf{D,} Growth of a stable $\text{HEX}_L$ crystal alongside the appearance of binary crystal precritical nuclei;  
\textbf{E,} Emergence of multiple $\text{H}_2$ nuclei (large particles in yellow and small particles in orange) from the phase-separated fluid.  
}
\label{fig:eos}
\end{figure*}

Previous studies on additive binary hard disk mixtures have primarily focused on size ratios $\alpha = 0.71$ and higher~\cite{Doty2002,Huerta2012,Isobe2016,Isobe2016a}.  
These studies, which examined the packing fraction--pressure equation of state $P(\phi)$, concluded that crystallization was either absent~\cite{Doty2002,Huerta2012} or limited to small crystalline grains of the large particles~\cite{Isobe2016,Isobe2016a}.  
Here, we revisit these studies and compute the equation of state to address existing discrepancies and to demonstrate unambiguously the formation of binary $\text{H}_2$ crystals.  
To systematically investigate phase behavior, we analyze the equation of state at three distinct size ratios, $\alpha = 0.60$, $0.64$, and $0.71$, while keeping the composition fixed at $x = 0.50$ and the system size at $N = 1000$.

We determined three equations of state (\cref{fig:eos}A) via simulations in the $NVT$ ensemble with periodic boundary conditions.  
Binary hard disk mixtures in the fluid state were slowly compressed, increasing the packing fraction in steps of $0.001$ from $\phi = 0.75$ to $\phi = 0.83$, while measuring the pressure following prior work~\cite{Isobe2016,Bommineni2025}.  
At each packing fraction, the system was equilibrated for $10^6 \tau$, where $\tau = \sqrt{m \sigma_L^2 / k_B T}$, with $k_B$ being the Boltzmann constant and $T$ being the temperature.  
At $\phi \geq 0.76$, multiple precritical nuclei composed of large particles emerged from the disordered fluid mixture (\cref{fig:eos}B,C).  
As the system was further compressed beyond $\phi = 0.78$, these nuclei merged to form a stable $\text{HEX}_L$ crystal (\cref{fig:eos}D).  
The crystal, coexisting with the fluid, continued to grow until the system reached a packing fraction of $\phi = 0.80$.  
Beyond this point, the system dynamics slowed down significantly, inhibiting further growth of the crystal [Fig.~S1 and Movie~S1 (supplementary material)].

The behavior of the system at higher packing fractions depends on the size ratio.  
For $\alpha = 0.60$ and $0.71$, the system remained in a state of phase coexistence, where a $\text{HEX}_L$ grain coexisted with the surrounding fluid.  
Even at the highest packing fractions explored, binary crystallization remained largely suppressed, consistent with prior studies.  
However, for $\alpha = 0.64$, which is close to the ideal size ratio of the $\text{H}_2$ crystal, we observed a different behavior.  
Simultaneously with the growth of the $\text{HEX}_L$ crystal, precritical nuclei of the $\text{H}_2$ crystal began to emerge.  
Small $\text{H}_2$ grains formed within the fluid surrounding the $\text{HEX}_L$ crystal~(\cref{fig:eos}E), although their growth was limited due to slow system dynamics at high packing fractions.

After compression was completed, we remelted the system by slowly reducing the packing fraction to test for hysteresis.  
The equation of state in the melting direction retraced that in the crystallization direction, and no hysteresis was observed.  
These results suggest that $\text{H}_2$ binary hard disk crystals can successfully form in additive hard disk mixtures, challenging previous assumptions about their absence in such systems.

\begin{figure*}
\centering
\includegraphics[width=1\linewidth]{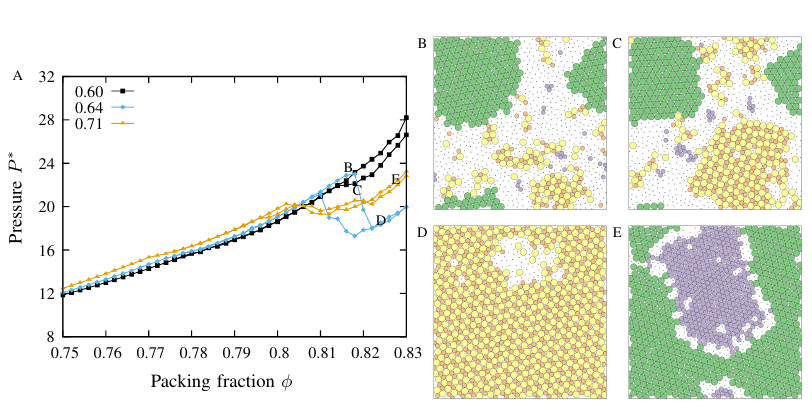}
\caption{
Crystallization of binary hard disk mixtures with swap moves.  
\textbf{A,} Packing fraction vs. pressure equation of state at size ratios $\alpha = 0.60$, $0.64$, and $0.71$.  
A sharp pressure drop at $\alpha = 0.64$ indicates a transition to a binary $\text{H}_2$ crystal.  
\textbf{B,} Stable $\text{HEX}_L$ crystal coexisting with multiple $\text{H}_2$ nuclei for $\alpha = 0.64$.  
\textbf{C,} Formation of a large $\text{H}_2$ crystal from the coalescence of multiple nuclei.  
\textbf{D,} Continued growth of the $\text{H}_2$ crystal and melting of the $\text{HEX}_L$ phase.  
\textbf{E,} Phase separation into $\text{HEX}_L$ and $\text{HEX}_S$ crystals for $\alpha = 0.71$.
}
\label{fig:eos-swap}
\end{figure*}

\subsection{Enhanced Equilibration with Swap Moves}
Because diffusion becomes the primary bottleneck in binary crystallization at high packing fractions, we introduced particle swap moves in our simulations~\cite{Bommineni2019,Bommineni2020,Ghimenti2024}.  
 A swap move was attempted whenever two particles of different sizes collided.
The particles were exchanged if the move did not generate any overlap with their neighbors.
This method accelerates equilibration by facilitating local rearrangements between small and large disks, allowing us to extend equation of state measurements beyond $\phi = 0.80$ for the three size ratios considered (\cref{fig:eos-swap}A).  

For $\alpha = 0.60$, small $\text{HEX}_L$ grains appeared within the fluid, but no significant structural changes occurred, even at the highest packing fractions.  
At $\alpha = 0.64$, however, the behavior was markedly different.  
Multiple $\text{H}_2$ crystallites nucleated between $\phi = 0.80$ and $0.82$ (\cref{fig:eos-swap}B).  
Upon further compression, the system underwent a sharp transition marked by a sudden pressure drop, indicating a transformation from phase coexistence to a single, nearly defect-free $\text{H}_2$ crystal.  
During this process, existing $\text{HEX}_L$ domains melted as the $\text{H}_2$ phase expanded, eventually forming a large, continuous grain spanning the simulation box (\cref{fig:eos-swap}(C,D), Fig.~S2, Movie~S2).  

By contrast, for $\alpha = 0.71$, the system did not form a binary crystal.  
Instead, it gradually separated into coexisting $\text{HEX}_S$ and $\text{HEX}_L$ domains for $\phi > 0.80$ (\cref{fig:eos-swap}E), consistent with a preference for species-specific crystallization at larger size ratios.  
These findings illustrate the sensitivity of crystallization pathways to size ratio and demonstrate that swap moves can reveal ordering transitions otherwise kinetically suppressed.  
We also observe that, even with enhanced sampling, crystallization exhibits hysteresis between compression and decompression trajectories.

\subsection{Crystal State Diagrams}

Due to the complex crystallization pathways in binary hard disk mixtures and the subtle interplay between packing fraction, size ratio, and composition, we perform high-resolution simulations to construct state diagrams.  
These diagrams provide a comprehensive overview of the phase behavior across a range of parameters, enabling a systematic understanding of how different crystalline structures emerge.  
Self-assembly simulations were run for $10^7 \tau$ at each combination of packing fraction and size ratio.  
We explored the packing fraction range $\phi = 0.79$--$0.83$ and size ratios $\alpha = 0.60$--$0.72$ at compositions $x = 0.50$, $0.66$, and $0.75$.  
This parameter space includes the ideal condition for $\text{H}_2$ crystallization at $\alpha = 0.638$ and $x = 0.50$, which yields a densest packing~\cite{Fernique2024} of $\phi \approx 0.90$.

\begin{figure*}
\centering
\includegraphics{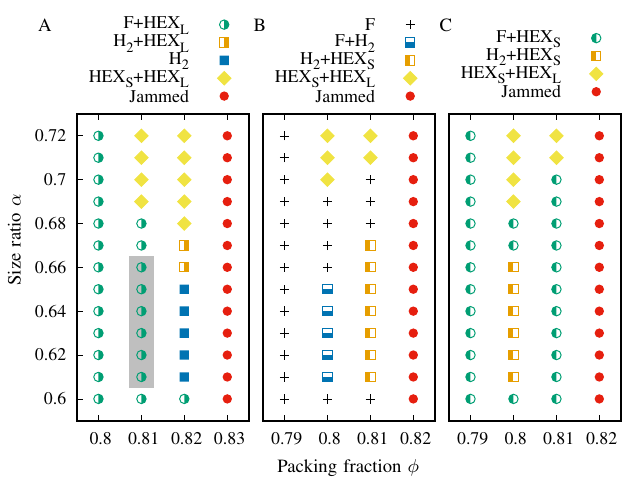}
\caption{
Crystal state diagrams at compositions \textbf{A,} $x = 0.50$, \textbf{B,} $0.66$, and \textbf{C,} $0.75$.  
Symbols represent simulation outcomes as a function of size ratio $\alpha$ and packing fraction $\phi$.  
Half-filled symbols indicate coexistence between fluid and crystalline domains (small, large, or binary).  
Filled symbols indicate phase separation into two crystalline domains or the formation of a single binary crystal or jammed state.  
Nearly defect-free $\text{H}_2$ crystals appear near the ideal size ratio $\alpha = 0.638$ and moderate packing fractions.  
The gray region in panel (A) highlights a metastable regime discussed in Subsection~III~D.
Each state point was simulated twice; a crystalline phase was assigned if observed in either run.
}
\label{fig:PD}
\end{figure*}

We first discuss results for $x = 0.50$ (\cref{fig:PD}A).
At high packing fractions, $\phi \geq 0.83$, the system becomes jammed across all size ratios studied.  
At $\phi = 0.80$, the system generally undergoes a phase transformation into coexisting fluid and $\text{HEX}_L$ crystals.  
At $\phi = 0.81$, large size ratios lead to full phase separation into coexisting $\text{HEX}_S$ and $\text{HEX}_L$ domains.  
In contrast, at smaller size ratios, the system enters a metastable regime and exhibits non-classical nucleation pathways (gray region in \cref{fig:PD}A, discussed in Subsection~III~D).  
At $\phi = 0.82$, nearly defect-free $\text{H}_2$ crystals form for $\alpha \leq 0.65$.  
For $\alpha = 0.66$ and $0.67$, the system instead returns to phase coexistence between fluid and $\text{HEX}_L$ crystals.  
This suggests that even small deviations from the ideal size ratio can significantly hinder stable $\text{H}_2$ crystal formation.  

As suggested by the equation of state results, $\text{H}_2$ crystals can also emerge from phase-separated fluids, especially when equimolar compositions lead to coexistence between fluid and $\text{HEX}_L$.  
This raises the possibility that an excess of small particles may facilitate binary crystallization~\cite{Allen2022}.  
To test this, we performed additional simulations at $x = 0.66$ and $x = 0.75$ (\cref{fig:PD}B,C).  
For both compositions, the system becomes jammed when $\phi \geq 0.82$.  
At $\phi = 0.79$, the system remains in a fluid state for $x = 0.66$, indicating that moderate enrichment in small particles does not yet trigger crystallization.  
However, at $x = 0.75$, phase separation occurs, producing coexisting fluid and $\text{HEX}_S$ crystals.  
At $\phi = 0.80$, both high and intermediate size ratios show coexistence between $\text{HEX}_S$ and $\text{HEX}_L$ crystals, consistent with the equimolar case.  
At intermediate size ratios, $\text{H}_2$ crystals form either alongside fluid or in coexistence with $\text{HEX}_S$ crystals.  
For $x = 0.75$, $\text{H}_2$ crystals appear only at $\phi = 0.80$ and always coexist with $\text{HEX}_S$.  
These results confirm that composition strongly modulates the stability and accessibility of the $\text{H}_2$ phase.

\subsection{Metastable Crystallization Pathways}

We now discuss non-classical nucleation pathways observed in hard disk mixtures, as highlighted in the state diagrams of \cref{fig:PD}A within the narrow gray region of parameter space.  
These pathways illustrate the system's complex phase transformation behavior, which deviates from the classical nucleation framework.  

Initially, the hard disk mixtures exist in a disordered fluid phase.  
Over time, they undergo a phase transition, forming a metastable $\text{H}_2$ crystal.  
However, this binary crystal is not long-lived and eventually melts.  
As the system evolves further, it gives rise to $\text{HEX}_L$ crystals coexisting with a fluid mixture of particles.  
This sequence of phase transformations exemplifies non-classical nucleation, where intermediate metastable states, such as the transient $\text{H}_2$ phase, play a critical role in the overall transition process.  

\begin{figure*}
\centering
\includegraphics[width=0.8\linewidth]{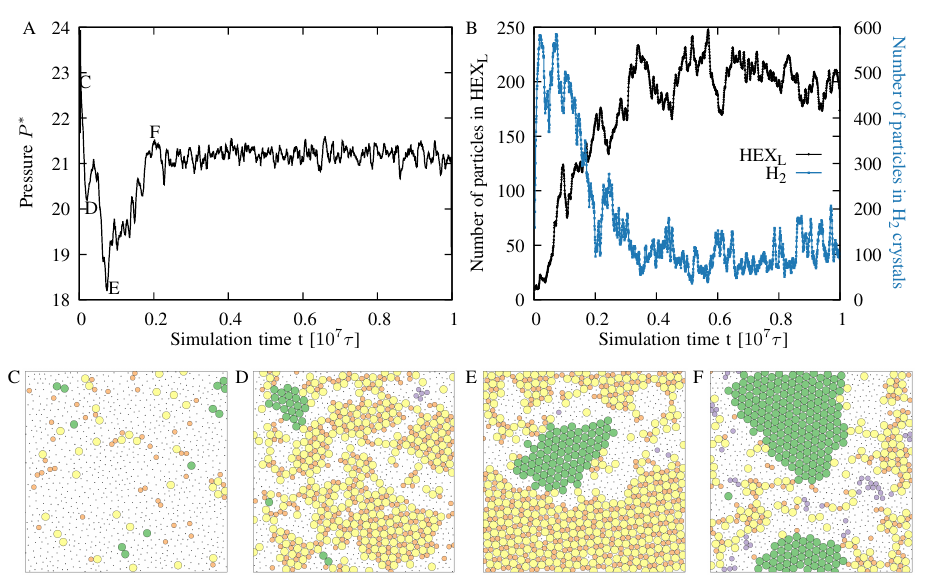}
\caption{
Metastable nucleation pathway in binary hard disk mixtures at $\phi = 0.81$, $\alpha = 0.63$, and $x = 0.50$, as highlighted in \cref{fig:PD}A.  
\textbf{A,} Evolution of reduced pressure with simulation time.  
\textbf{B,} Time-dependent sizes of $\text{H}_2$ and $\text{HEX}_L$ crystals.  
\textbf{C,} Disordered fluid mixture at the start of the simulation.  
\textbf{D,} Formation of multiple $\text{H}_2$ crystallites and a small $\text{HEX}_S$ domain at $t = 2.5 \times 10^5 \tau$.  
\textbf{E,} Simultaneous growth of $\text{H}_2$ and $\text{HEX}_L$ crystals.  
\textbf{F,} Melting of the $\text{H}_2$ crystal and stabilization of the $\text{HEX}_L$ crystal at $t = 2 \times 10^6 \tau$.
}
\label{fig:Nucleation}
\end{figure*}

To better understand this behavior, we monitor pressure and the sizes of the $\text{H}_2$ and $\text{HEX}_L$ crystals over time.  
An example of the pressure evolution at $\phi = 0.81$ and $\alpha = 0.63$ is shown in \cref{fig:Nucleation}A.  
The corresponding evolution of $\text{H}_2$ and $\text{HEX}_L$ crystal sizes is shown in \cref{fig:Nucleation}B.  

At the beginning of the simulation, the system is in a disordered fluid state (\cref{fig:Nucleation}C).  
By $t = 2.5 \times 10^5 \tau$, multiple $\text{H}_2$ crystals have formed (\cref{fig:Nucleation}D).  
These crystals continue to grow and eventually merge into a single large domain containing $\sim$600 particles in total (\cref{fig:Nucleation}E).  
Simultaneously, $\text{HEX}_L$ crystals begin to grow from the surrounding phase-separated fluid.  

However, the $\text{H}_2$ crystal is short-lived.  
It gradually shrinks as the $\text{HEX}_L$ domain grows and stabilizes around $t = 2 \times 10^6 \tau$ (\cref{fig:Nucleation}F, Fig.~S3, Movie~S3).  
At this point, the largest $\text{HEX}_L$ crystal contains $\sim$250 particles, while the $\text{H}_2$ phase continues to form and melt intermittently within the fluid.  
This dynamic behavior underscores the metastable nature of the binary crystal and its role as an intermediate structure during crystallization.

To ensure that our conclusions are not biased by the choice of neighbor definition, we repeated the cluster-size analysis using the SANNex algorithm instead of Voronoi neighbors.
Cluster sizes for $\text{HEX}_L$ were identical, while those for the $\text{H}_2$ crystal showed close quantitative agreement in both the maximum size during nucleation and the subsequent evolution (~Fig.~S4).
This confirms that the observed non-classical nucleation pathways, including the metastable transformation of $\text{H}_2$ crystals and the growth of $\text{HEX}_L$ domains, are robust to the neighbor-identification method.

\section{Conclusions}

Our simulations of additive binary hard disk mixtures show that complex crystallization pathways emerge from a balance of thermodynamic driving forces and kinetic constraints.  
The $\text{H}_2$ binary crystal forms only within a narrow window of packing fractions and size ratios, and its self-assembly is strongly influenced by competing phase separation into monodisperse hexagonal domains.  

Enhanced sampling techniques such as particle swap moves enable the system to overcome slow dynamics and reach near-equilibrium states, revealing transitions that are otherwise kinetically suppressed.  
In particular, we observe that crystallization may proceed through transient, metastable intermediates, pointing to non-classical nucleation pathways that differ from conventional two-step scenarios.  

The sensitivity of phase behavior to composition, size asymmetry, and density suggests opportunities to guide assembly through fine control of mixture parameters.  
These insights may inform future efforts to design colloidal materials that exploit entropy for structure formation in two dimensions.  
Further exploration of other predicted binary crystals could help map the broader landscape of accessible phases in hard particle mixtures.

\section{Supplementary Material}

See the supplementary material for Figs.~S1--S3 and Movies S1 to S3, along with their descriptions. Figure S4 compares  the cluster sizes of $\text{HEX}_L$ and $\text{H}_2$ as determined using the Voronoi and SANNex neighbor detection algorithms.

\begin{acknowledgments}
We acknowledge support by the Deutsche Forschungsgemeinschaft (DFG, German Research Foundation) under Project ID 416229255 (SFB 1411).
P.K.B. acknowledges NIT Warangal and SFB 1411 for enabling a sabbatical stay at FAU Erlangen.
HPC resources provided by the Erlangen National High Performance Computing Center (NHR@FAU) under NHR Project No. CRC1411D04 are gratefully acknowledged.

\section*{Author declarations}
\subsection*{Conflict of Interest}
The authors have no conflicts to disclose.

\subsection*{Author Contributions}
\textbf{Appala Naidu Rayavarapu:} Data curation (lead); Formal analysis (lead); Investigation (lead); Visualization (lead); Writing -- original draft (lead). \textbf{Navid Panchi:} Formal analysis (equal). \textbf{Michael Engel:} Conceptualization (equal); Resources (lead); Writing -- review \& editing (lead). \textbf{Praveen K. Bommineni:} Conceptualization (lead); Supervision (lead); Writing -- original draft (equal); Writing -- review \& editing (equal).

\section*{Data Availability}
The data that support the findings of this study are available from the corresponding author upon reasonable request.

\end{acknowledgments}

\clearpage
\onecolumngrid
\begin{center}\large\textbf{SUPPLEMENTARY MATERIAL}\end{center}
\setcounter{figure}{0}
\renewcommand{\thefigure}{S\arabic{figure}}
\begin{figure}[!ht]
\centering\includegraphics[width=0.75\linewidth]{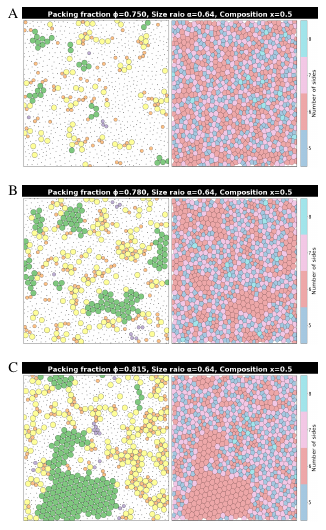}
\caption{
Crystallization of binary hard disk mixtures without swap moves, as shown in Movie~S1. 
\textbf{A,} At packing fraction $\phi=0.75$, \textbf{B,} $\phi=0.78$ and \textbf{C,} $\phi=0.815$ correspond to size ratio $\alpha=0.64$ and composition $x=0.50$.
In each panel, the left image shows the particle configuration with clusters identified via Voronoi construction and the local order parameter, while the right image displays the corresponding Voronoi. 
Fluid-like particles are shown as smaller dots to distinguish them from crystalline regions.
}
\label{fig:SM1}
\end{figure}

\begin{figure}[!ht]
\centering
\includegraphics[width=0.75\linewidth]{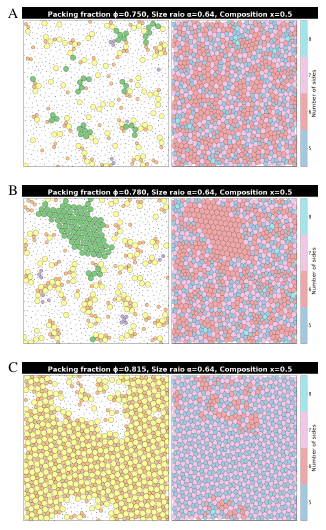}
\caption{
Crystallization of binary hard disk mixtures with swap moves as shown in Movie~S2.
\textbf{A,} At packing fraction $\phi=0.75$, \textbf{B,} $\phi=0.78$ and \textbf{C,} $\phi=0.815$ correspond to size ratio $\alpha=0.64$ and composition $x=0.50$.
In each panel, the left image shows the particle configuration with clusters identified via Voronoi construction and the local order parameter, while the right image displays the corresponding Voronoi. 
Fluid-like particles are shown as smaller dots to distinguish them from crystalline regions.
}
\label{fig:SM2}
\end{figure}

\begin{figure}[!ht]
\centering
\includegraphics[width=0.75\linewidth]{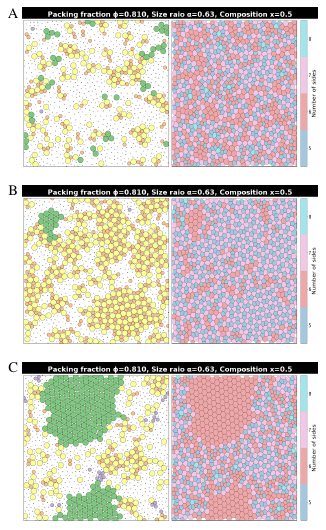}
\caption{
Metastable nucleation pathways at $\phi=0.81$, $\alpha = 0.63$ and $x=0.50$ as shown in Movie~S3. 
Simulation snapshots at \textbf{A,}  $t=100\tau$, \textbf{B,}  $t=2.5\times10^5 \tau$ and \textbf{C,}  $t=2\times 10^6 \tau$.
In each panel, the left image shows the particle configuration with clusters identified via Voronoi construction and the local order parameter, while the right image displays the corresponding Voronoi. 
Fluid-like particles are shown as smaller dots to distinguish them from crystalline regions.
}
\label{fig:SM3}
\end{figure}

\begin{figure}[!ht]
\centering
\includegraphics[width=0.75\linewidth]{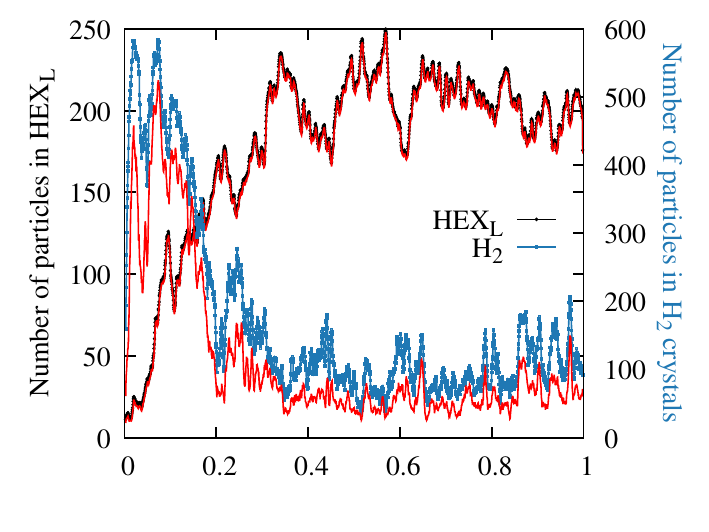}
\caption{
Evolution of $\text{HEX}_L$ and $\text{H}_2$ cluster sizes.
Cluster sizes were determined using two approaches: the Voronoi construction and the two-dimensional Solid-Angle Nearest-Neighbor extended (SANNex) algorithm.
Red continuous lines represent results from the SANNex method, while black and blue symbols correspond to the Voronoi method.
Cluster sizes of $\text{HEX}_L$ matches in both methods. 
In the case of the $\text{H}_2$ crystal, the two methods also show close agreement. 
}
\label{fig:SM4}
\end{figure}

\end{document}